\documentclass[sigconf,balance=false]{aamas}

\usepackage{adjustbox}
\usepackage{etoolbox}
\hypersetup{keeppdfinfo}
\doi{SEYR5220}

\makeatletter
\gdef\@copyrightpermission{
  \begin{minipage}{0.2\columnwidth}
   \href{https://creativecommons.org/licenses/by/4.0/}{\includegraphics[width=0.90\textwidth]{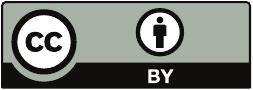}}
  \end{minipage}\hfill
  \begin{minipage}{0.8\columnwidth}
   \href{https://creativecommons.org/licenses/by/4.0/}{This work is licensed under a Creative Commons Attribution International 4.0 License.}
  \end{minipage}
  \vspace{5pt}
}
\makeatother

\setcopyright{ifaamas}
\acmConference[AAMAS '26]{Proc.\@ of the 25th International Conference
on Autonomous Agents and Multiagent Systems (AAMAS 2026)}{May 25 -- 29, 2026}
{Paphos, Cyprus}{C.~Amato, L.~Dennis, V.~Mascardi, J.~Thangarajah (eds.)}
\copyrightyear{2026}
\acmYear{2026}
\acmDOI{http://doi.org/10.65109/SEYR5220}
\acmPrice{}
\acmISBN{}

\makeatletter
\patchcmd{\@mkbibcitation}
  {IFAAMAS, \ref{TotPages}~\@pages@word.}
  {IFAAMAS, pp.~4164--4166.}
  {}{\ClassError{aamas}{Could not set the published page range}{Check the reference-format definition.}}
\makeatother

\acmSubmissionID{<<submission id>>}

\title
{LLM-Guided Multi-Agent Evacuation Coordination via Episodic Memory and Cognitive Task Analysis}
\subtitle{Demonstration Track}

\author{Roman Sultimov}

\author{Aleksandr Volkov}

\author{Mile Mitrovic}

\author{Yury Maximov}

\begin{abstract}
We demonstrate \footnote{Demonstration video: https://youtu.be/oliDIjvz\_Sw} an LLM-guided multi-agent platform for coordinating evacuations during wildfires. A lightweight \textit{Commander} agent observes traffic congestion and wildfire spread in a simulated environment and issues high-level routing decisions that mimic emergency management actions. \textit{User} agents receive these decisions, locally observe nearby behavior, and choose how to evacuate.
We design the Commander to be safe, interpretable, and intended to transfer across settings (number of agents, geographies, wildfire scenarios). On a synthetic city benchmark with 150 user agents, our reinforcement learning policy achieves strong in-distribution performance (92.6\% evacuation rate) but degrades under a zero-shot fire shift to 67.1\%. The LLM Commander improves the zero-shot evacuation rate to 74.2\% without memory, and up to 82.5\% with episodic memory, mainly by reducing agent timeouts. We also introduce a cognitive task analysis perspective that makes the Commander decision making process fully auditable by humans.
Our interactive demo illustrates these results and supports debugging, ablations, and future learning for both AI systems and human operators.
\end{abstract}


\newcommand{\BibTeX}{\rm B\kern-.05em{\sc i\kern-.025em b}\kern-.08em\TeX}

\begin{document}


\pagestyle{fancy}
\fancyhead{}


\maketitle 
\hypersetup{
  pdftitle={LLM-Guided Multi-Agent Evacuation Coordination via Episodic Memory and Cognitive Task Analysis},
  pdfauthor={Roman Sultimov, Aleksandr Volkov, Mile Mitrovic, Yury Maximov},
  pdfdoi={10.65109/SEYR5220},
  pdfsubject={AAMAS 2026, pp. 4164-4166. DOI: 10.65109/SEYR5220},
  pdfkeywords={LLM agents; multi-agent reinforcement learning; evacuation; DOI: 10.65109/SEYR5220}
}

\section{Introduction}
Large-scale wildfire evacuation is a high-stakes, data-scarce problem with a small number of historical events highly varying across time and geography available. As a result, real emergency management systems often operate in zero- or few-shot settings and must rely on training and testing in synthetic environments. This also creates a key requirement: methods should adapt to distribution shifts (e.g., a new ignition location or a different congestion pattern) while remaining efficient and interpretable to human experts \cite{sultimov2026auditable}.

Our system uses a two-level architecture. First, each vehicle follows a learned stochastic reinforcement learning policy. Second, an LLM-based \textit{commander} performs sparse coordination: it observes congestion and wildfire spread and occasionally issues broad, network-level routing rules \cite{lukashevich2021power, lukashevich2023importance}. 

To support human interpretability, we add a cognitive task analysis (CTA) perspective of the commander: for each commander rule, we log key hints behind decision (e.g., fire side, bridge congestion, etc) and summarize them as simple rules of decision tree. 

\section{Related Work and Contribution}
Large-scale evacuation planning has been widely studied using optimization and simulation-based methods, including approaches that reduce route congestion and methods for routing and scheduling under disasters \cite{even2015convergent,kuhlman2020increasing,islam2024strategic}. Recent learning-based approaches also coordinate road conditions adaptation~\cite{xie2025signage} while performance under hazard shifts (e.g. new fire locations) is in question.

LLMs have recently been successfully used as high-level tool for grounded decision making~\cite{ahn2022saycan}, and as software frameworks for multi-agent conversation and tool use~\cite{wu2023autogen,guo2024llm_mas_survey,li2024survey_llm_mas_vicinagearth}. Episodic memory mechanisms are essential to improve recall and adaptation in reinforcement learning~\cite{blundell2016episodic,ritter2018episodic,suraveikin2026efficient} and are increasingly seen as a core capability for agents built with LLMs~\cite{hatalis2023memory_matters,xu2025amem,liu2025cer}. Finally, cognitive task analysis and the critical decision method can elicit expert hints and turn them into an explicit decision structure~\cite{cooke1994knowledge_elicitation,hoffman1998cdm,brown2025cta_context}.

Our demonstration makes a practical contribution: a reproducible pipeline that combines (1) a strong reinforcement learning baseline based on proximal policy optimization, (2)  LLM commander mimicking emergency response, and (3) an a combination of episodic memory with cognitive task analysis (CTA) resulting in human-interpretable decision rules that can be employed by practitioners to improve evacuation procedures and save human lives.

\section{Methodology and Results}
\begin{figure*}[t]
  \centering
  \includegraphics[width=.40\linewidth]{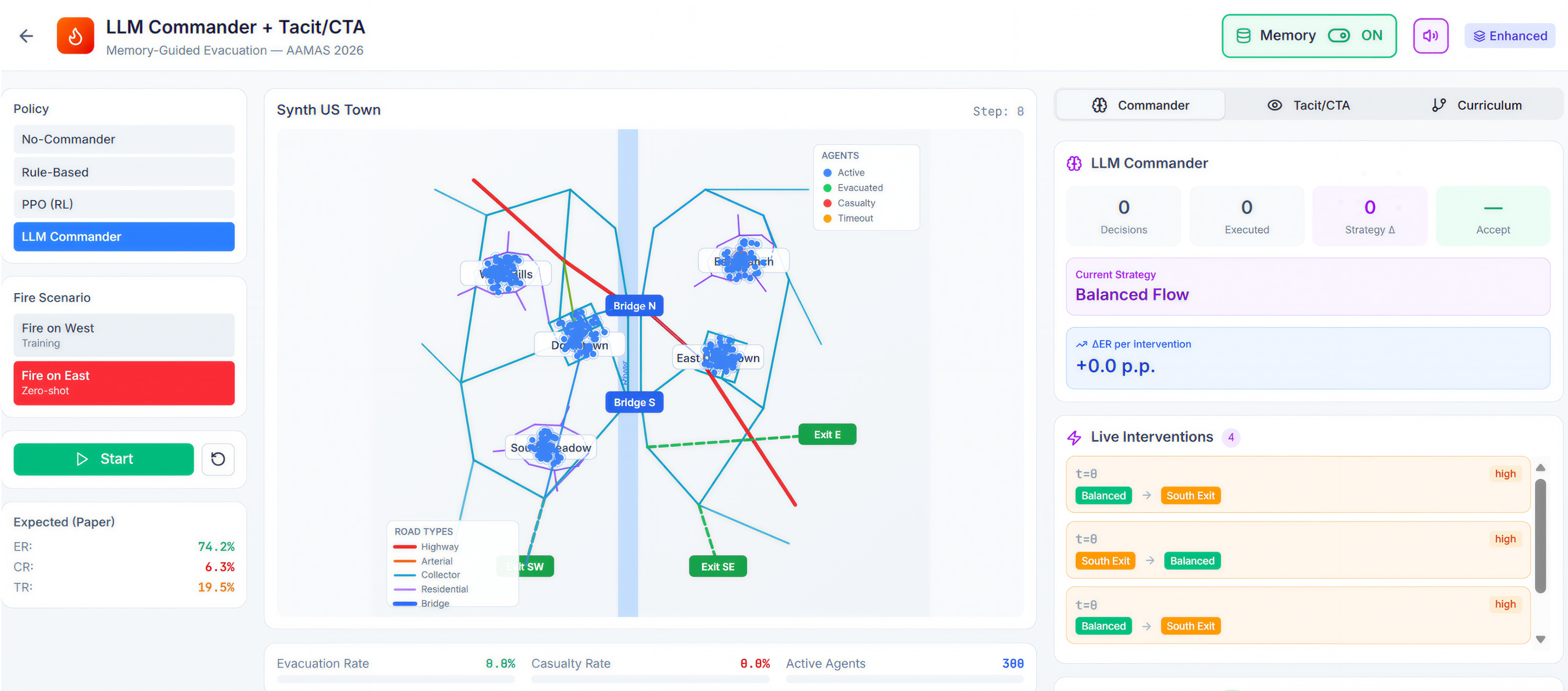}
  \includegraphics[width=.25\linewidth]{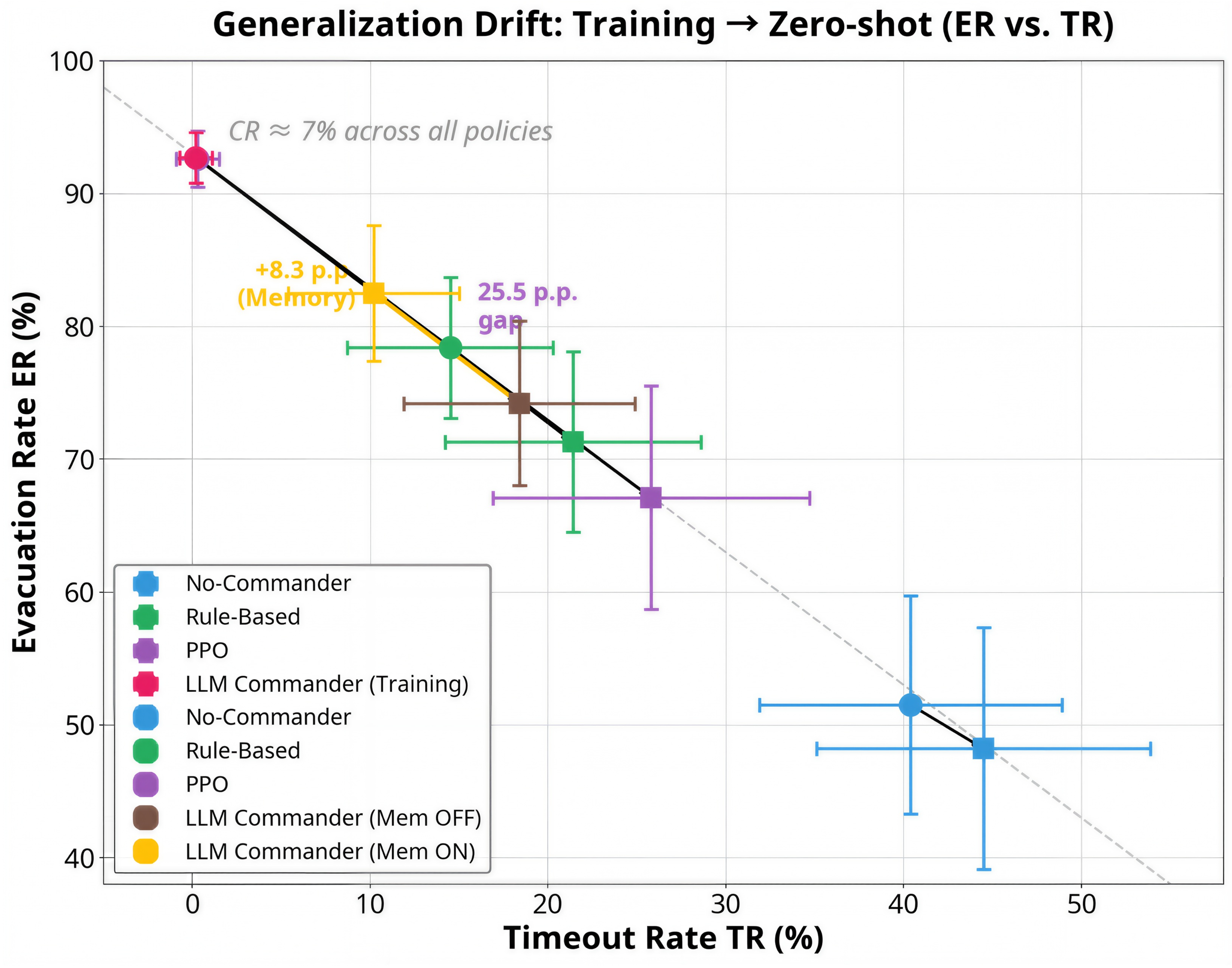}
  \caption{Left: Demo user interface showing the Commander policies, executed actions, and retrieved episodes. Right: generalization change in ER-TR space (training \(T\) \(\Rightarrow\) zero-shot \(Z\)); episodic memory reduces timeouts for the LLM policy.}
  \label{fig:ui}
  \vspace{-2mm}
\end{figure*}

\textbf{Methodology.} We simulate evacuation in SUMO~\cite{behrisch2011sumo} on a non-orthogonal city given by a road network with two scenarios:
``Fire on the West'' and ``Fire on the East'' .
Each episode ends when all agents are either evacuated, become casualties, or time out. 
\begin{table*}[t]
\centering
\footnotesize
\caption{Main results on Synth US Town (mean $\pm$ std over 20 random seeds; 150 agents/episode). Fire-on-West is the training distribution; Fire-on-East is zero-shot. \textit{Mem ON} is evaluated only over ``Fire on the East''.}
\vspace{-2mm}
\label{tab:main_results}
\adjustbox{width=.7\textwidth}{
\begin{tabular}{lcccccc}
\toprule
\textbf{Policy} & \textbf{ER (Train) } & \textbf{CR (Train)} & \textbf{TR (Train)} & \textbf{ER (Zero-shot)} & \textbf{CR (Zero-shot)} & \textbf{TR (Zero-shot)} \\
\midrule
No-Commander (Random) & 51.5 $\pm$ 8.2 & 7.3 $\pm$ 1.1 & 41.2 $\pm$ 7.8 & 48.2 $\pm$ 9.1 & 7.5 $\pm$ 1.3 & 44.3 $\pm$ 8.5 \\
Rule-Based & 78.4 $\pm$ 5.3 & \textbf{7.2 $\pm$ 0.9} & 14.4 $\pm$ 4.8 & 71.3 $\pm$ 6.8 & 7.4 $\pm$ 1.0 & 21.3 $\pm$ 6.2 \\
PPO (RL) & 92.6 $\pm$ 2.1 & 7.4 $\pm$ 0.8 & \textbf{0.0 $\pm$ 0.0} & 67.1 $\pm$ 8.4 & 7.6 $\pm$ 1.1 & 25.3 $\pm$ 7.9 \\
LLM Commander (Memory Off) & \textbf{92.7 $\pm$ 1.9} & 7.3 $\pm$ 0.7 & \textbf{0.0 $\pm$ 0.0} & 74.2 $\pm$ 6.2 & 7.4 $\pm$ 0.9 & 18.4 $\pm$ 5.8 \\
LLM Commander (Memory On) & -- & -- & -- & \textbf{82.5 $\pm$ 4.1} & \textbf{7.3 $\pm$ 0.8} & \textbf{10.2 $\pm$ 3.9} 
\end{tabular}
}
\vspace{-2mm}
\end{table*}

We compare four policies: (a)
no commander (Random), (b) rule Based (static heuristics), (c) proximal policy optimization (PPO, trained over ``Fire on the West'' data)~\cite{gu2021proximal}, and (d) LLM Commander standing for PPO with sparse rules (i.e. accidental road closures).
We ablate the commander by enabling/disabling episodic memory; CTA rules are logged for interpretability and do not affect control.
For Memory On regime, the memory bank is populated only from episodes in the training scenario (``Fire on the West'') and does not include any episodes from the zero-shot test distribution.
%
Rule-based static heuristic that routes all agents away from the fire origin (use the south bridge if the fire is on the west side; use the north bridge if the fire is on the east side). No runtime adaptation.

We adapt reinforcement learning episodic memory mechanisms to retrieve prior strategies under similar directions~\cite{blundell2016episodic,ritter2018episodic,sultimov2026respond}.
Each episode produces a summary vector $e \in \mathbb{R}^d$ encoding scenario data (fire location, congestion patterns) and outcome metrics \cite{mitrovic2023data}.
The memory stores tuples $m_i = (e_i, s_i, o_i),$
where $s_i$ is the strategy (such as Balanced-Flow, South-Exit-Bias) and $o_i$ the outcome.
Given a current situation embedding $e_t$, we retrieve top-$k$ episodes by cosine similarity, $\mathrm{sim}(e_t,e_i)$. 
The commander conditions its next intervention on retrieved episodes $\mathcal{N}_k(e_t)$, preferring strategies with higher observed evacuation rate and lower timeout rate under similar cues.
We expose the commander internal decision factors as a small set of interpretable rules ~\cite{kononykhin2024data,sukhorukov2026hierarchical}.

We compute a rule-weighted explanation score 
$Q_{\mathrm{CTA}}(\sigma \mid s_t)=\sum_{j} w_j\, c_j(\sigma, s_t)$
to summarize which rules supports the selected strategy $\sigma_t$.
%
The LLM commander is high-level strategy selector analyzing the current state, retrieves similar episodes from memory and selecting a strategy based on the LLM-generated rationale. 

\section{Results} We evaluate 20 random episodes with 150 agents each. We report three per-episode agent rates: Evacuation Rate (ER) (percent evacuated), Casualty Rate (CR) (percent killed), and Timeout Rate (TR) (percent not evacuated before the time limit). By definition, ER + CR + TR = 100\%.
Figure~\ref{fig:ui} (right) shows generalization drift in ER–TR space from training to zero-shot evaluation, and Table~\ref{tab:main_results} reports mean$\pm$std across runs. PPO and the LLM Commander perform similarly during training (ER $92.6$--$92.7\%$) but both drop in zero-shot. The LLM Commander generalizes better than PPO (ER $74.2\%$ vs.\ $67.1\%$), mainly by reducing timeouts (TR $18.4\%$ vs.\ $25.3\%$); CR stays nearly constant at $7$--$8\%$. Adding episodic memory (zero-shot only) further improves ER to $82.5\%$ and reduces TR to $10.2\%$, supporting the claim that memory retrieval and explicit strategy updates matter under distribution shift.
In this benchmark, the Casualty Rate (CR) changes only slightly across policies and scenarios (Table~\ref{tab:main_results}). As a result, most performance differences show up as a near one-to-one TR $\rightarrow$ ER shift in the ER-TR plane, Fig.~\ref{fig:ui}. CR is nearly policy-independent: ignoring the fire changes CR only from $7.1\%$ to $7.3\%$, a $16\times$ faster fire changes CR by at most $1.4\%$, and all casualties occur within $\le 7$ steps (median $0$), before coordination can help. Thus, in Synth US Town, CR is driven mainly by initial proximity to ignition, while policy quality mostly reduces congestion and timeouts (TR). Richer hazard models (e.g., delayed ignition) may make CR more policy-dependent \cite{marusov2024long, taniushkina2024case, shevchenko2024climate, pilyugina2025physics, mozikov2023long}.

\section{Demo Interface} 
The demo provides (i) a live map view with wildfire and congestion dynamics, (ii) the commander rules log and acceptance rate by the users, (iii) episodic memory retrieval of similar past episodes, and (iv) CTA-derived rules, rationales, and decision tree interpretability.

\section{Conclusion}
Since fatalities mainly occur before coordination can take effect, policy gains in this benchmark appear almost entirely as TR$\rightarrow$ER conversion; episodic memory moves performance along this trade-off under hazard shift. We present a memory-guided LLM Commander for multi-agent evacuation that improves zero-shot performance under hazard shifts, along with a reproducible pipeline and an interpretable interface for analyzing high-level coordination decisions.

\bibliographystyle{ACM-Reference-Format} 
\bibliography{references}



\end{document}